\documentclass[twocolumn,aps,prb,floatfix,groupedaddress,nofootinbib,sortedaddress,longbibliography,notitlepage]{revtex4-2}
\usepackage[T1]{fontenc}
\usepackage{bm}
\usepackage[ansinew]{inputenc}
\usepackage{graphicx, color, soul}
\usepackage[usenames,dvipsnames, pdftex]{xcolor}

\usepackage{dcolumn}
\usepackage{amsmath,amsfonts, amssymb, amsthm, dsfont}
\usepackage[mathscr]{eucal}

\usepackage{textcomp}
\usepackage{appendix}

\usepackage{bm}
\usepackage{tabularx, booktabs}
\usepackage{multirow}

\usepackage[colorlinks, breaklinks, 
linkcolor=Blue,
citecolor=Blue,
urlcolor=Blue]{hyperref}           
\usepackage[all]{hypcap} 

\usepackage{enumitem}
\usepackage[normalem]{ulem}

\begin{document}
	\title{Single and Two-Spin Excitations in a Mixed-Spin $1/2$--$1$--$1/2$ Trimer Chain}

	\author{Prabhakar}
	\email{prabhakarverma004@gmail.com}
	
	\affiliation{Department of Physics, Indian Institute of Technology Bombay, Mumbai 400076, India}
	
	\begin{abstract}
		Recent experimental realizations of fractional excitations in quantum spin trimer systems have stimulated interest in the community to explore excitation spectra extensively.
		We theoretically investigate the magnetic excitations of a one-dimensional mixed-spin trimer chain composed of spin-$1/2$ and spin-$1$ moments.
		By systematically studying the single-spin and two-spin dynamical response functions using Lanczos diagonalization, we characterize the resulting excitation branches and their spectral weights, thereby providing insight into the microscopic origin of the observed magnetic excitations. We report the gapped excitation spectrum of the $1/2$--$1$--$1/2$ mixed-spin trimer chain and identify the associated \emph{triplon-1}, \emph{triplon-2}, composite \emph{triplons}, and composite excitations arising from the combination of \emph{triplon} \& \emph{penton} modes.
		Our results reveal the role of the trimer and coupled-trimer energy level structures in determining the magnetic excitation spectrum and provide a basis for understanding the spectroscopic signatures of mixed-spin trimer systems.
	\end{abstract}

	\date{\today}
	
	\maketitle

	\section{Introduction}

	The dynamical excitation spectrum of a quantum many-body system provides fundamental insights into its underlying microscopic interactions and emergent collective behavior~\cite{Auerbach1994}. Heisenberg spin chains have been extensively investigated as paradigmatic models for exploring quantum correlations and magnetic excitations in low-dimensional systems~\cite{Bethe1931,BA1,BA2,Giamarchi_2003}. In particular, the spin-$1/2$ antiferromagnetic Heisenberg chain exhibits gapless excitations, in contrast to the spin-$1$ Heisenberg chain, which possesses a finite excitation gap known as the Haldane gap~\cite{Haldane1983,Buyers1986,Affleck1989}. The excitation spectra of quantum spin systems exhibit a rich variety of phenomena, ranging from fractionalized excitations~\cite{Mourigal2013,PhysRevB.55.12510} and bound states~\cite{bound_magnon1,bound_states_exp} to multiparticle continua~\cite{multi_spinon} and characteristic excitation modes associated with quantum critical points~\cite{qcp_ins}.
	
	The relevance of excitation spectra is underscored by their extensive experimental investigation in a broad range of quantum materials. In quasi-one-dimensional antiferromagnets, such as SrCuO$_2$~\cite{Zaliznyak2004}, inelastic neutron scattering (INS) has revealed broad, gapless spinon continua, providing evidence for the fractionalization of magnetic excitations in one dimension. In cuprate superconductors, such as La$_{2-x}$Sr$_x$CuO$_4$ and YBa$_2$Cu$_3$O$_{6+x}$, spectroscopic studies have uncovered dispersive magnetic excitations and paramagnon-like modes, providing insights into the evolution of magnetic correlations in doped systems~\cite{Lipscombe2009,Braicovich2010}. A very broad magnetic continuum has also been observed in frustrated quantum magnets, including the kagome antiferromagnet herbertsmithite~\cite{Han2012} and the Kitaev candidate material $\alpha$-RuCl$_3$~\cite{Banerjee2017}, stimulating considerable interest in fractionalized excitations and quantum spin-liquid physics. 
	
	Spin-trimer systems provide a natural platform for exploring how local quantum correlations influence the emergence and nature of collective magnetic excitations. A number of one-dimensional trimerized quantum magnets have been investigated experimentally and theoretically, with magnetic excitations often reflecting the discrete energy levels of individual trimers. INS measurements on $\mathrm{A_3Cu_3(PO_4)_4}$ ($\mathrm{A}=\mathrm{Ca},\mathrm{Sr},\mathrm{Pb}$) have demonstrated that their magnetic excitation spectra are governed primarily by antiferromagnetic nearest-neighbor intratrimer interactions, with much weaker inter-trimer couplings~\cite{Matsuda2005}. INS studies on $\mathrm{Ca_3Cu_{3-x}Ni_x(PO_4)_4}$ have also revealed excitations associated with transitions between the low-lying states of different trimer configurations, highlighting the role of the constituent spin magnitudes in determining their magnetic properties~\cite{furrer_prb_2007}. Other realizations, including ladder-like arrays of $\mathrm{Cu_3O_8}$ magnetic units and the one-dimensional trimer compound $\mathrm{Na_2Cu_3Ge_4O_{12}}$, further demonstrate the diversity of these systems~\cite{trimer_exp2,trimer_exp}. More recently, spin-$1/2$ antiferromagnetic trimer chains have been shown to host a very wide variety of fractional excitations, including spinon, doublon, and quarton modes \cite{Bera2022,Cheng2022-sum-rule}. Studies of trimerized quantum magnets have also extended to spin-$1$ chains, where magnetic ordering and excitation properties have been explored~\cite{hase_prb2006,bera_spin1,manoranjan1}. INS has played an important role in the study of single-spin-flip dynamics; however, it can not access multi-spin-flip excitations.
	
	Resonant inelastic X-ray scattering (RIXS)~\cite{RevModPhys.83.705,haverkort_prl_2010,rixs-nat-rev,rixs-prx-2,deGroot2024} offers a complementary route to investigating the excitation spectrum of correlated quantum materials. RIXS can probe magnetic excitations alongside orbital, charge, and lattice degrees of freedom. The effective scattering operator in RIXS can couple to composite excitations, making it sensitive to magnetic processes beyond the one-magnon sector. Theoretical work has shown that indirect RIXS intensity can encode dynamical correlations involving four spin operators~\cite{J.van_den_Brink_2006,van_den_Brink_2007}, and later bimagnon excitations have been observed experimentally in cuprate antiferromagnets~\cite{PhysRevLett.102.167401}. RIXS has also been used to map magnetic excitation dispersions and investigate collective spin dynamics in systems with strong spin-orbit coupling, including iridates~\cite{RevModPhys.83.705,PhysRevB.97.041102}. Its sensitivity to local crystal-field transitions provides information about the orbital excitations and has offered direct insight into the dynamics of orbital degrees of freedom~\cite{Moretti_Sala_2011}. A notable example is the observation of spin-orbital separation in the quasi-one-dimensional Mott insulator $\mathrm{Sr_2CuO_3}$, where the orbital excitation propagates independently of the spin excitation~\cite{spin_orb_sepr}. RIXS can also access charge-transfer processes, electron-hole excitations, and collective charge-order fluctuations depending on the incident photon energy and polarization~\cite{RevModPhys.83.705,rixs-prx-2,deGroot2024}. More recently, theoretical investigations of RIXS spectra on spin-$1/2$ trimer chains show the presence of composite modes of spinon, doublon, and quarton at higher energies~\cite{pra_rixs,dao_prb2025}.
	
	Mixed-spin quantum chains, comprising periodically arranged magnetic moments of different magnitudes, have been extensively studied as typical systems for quantum ferrimagnetism and competing magnetic interactions. More specifically, alternating spin-$1/2$ and spin-1 Heisenberg chains exhibit properties distinct from their uniform-spin counterparts, including ferrimagnetic ground states with both gapless ferromagnetic and gapped antiferromagnetic excitation branches. These systems have been investigated using a variety of analytical and numerical approaches~\cite{yamamoto1,yamamoto2,diptiman_prb,silva_prb}. Experimental realizations of mixed-spin chains, such as Ni--Cu molecular chains, have further established their relevance to low-dimensional quantum magnetism \cite{Tonegawa1998}. Mixed-spin chains with competing interactions have also been shown to exhibit rich phase diagrams, magnetization plateaus, and quantum phase transitions \cite{PhysRevB.78.064407}. We focus on the mixed-spin trimer consisting of two spin-$1/2$ moments and one spin-1 moment. Such a mixed-spin trimer is realized in the heterotrinuclear molecular nanomagnet
	$\left[(\mathrm{Cu}^{2+}L)_2\mathrm{Ni}^{2+}(\mathrm{H_2O})_2\right](\mathrm{ClO}_4)_2\cdot3\mathrm{H_2O}$ ~\cite{mixed_spin_exp}, which provides a molecular realization of a Cu$^{2+}$--Ni$^{2+}$--Cu$^{2+}$ spin-$1/2$--1--$1/2$ trimer. A subsequent study investigated bipartite and tripartite quantum correlations in this molecular nanomagnet, highlighting its rich multiplet structure~\cite{mixed_spin_exp1}.  Mixed-spin trimers have also been realized in the compounds $\mathrm{Ca_3Cu_{3-x}Ni_x(PO_4)_4}$ $(x=0,1,2)$ constitute a family of quantum spin-trimer systems in which Cu$^{2+}$ and Ni$^{2+}$ ions form linear magnetic trimers ~\cite{pomjakushin2007,podlesnyak2007}. The presence of appreciable inter-trimer interactions was also found to influence the overall magnetic structure~\cite{pomjakushin2007}, demonstrating the importance of coupling between trimers in extended magnetic systems. 
	
	Motivated by these experimental observations, we study a one-dimensional chain of coupled mixed-spin ($1/2$--$1$--$1/2$) trimers and explore how the local trimer multiplets evolve into collective excitations. We investigate the dynamical spin response of the mixed-spin trimer chain using Lanczos diagonalization. We compute the single-spin and the two-spin dynamical structure factors. Both quantities provide information about the excitation spectra, reveal the momentum dependence of the magnetic modes, and are directly relevant to the INS and RIXS experiments.
	
	The paper is organized as follows. In Sec.~\ref {model}, we first introduce the model for the one-dimensional interacting mixed-spin trimer chain investigated in this paper. We then explain the response functions used in this study and their connection with the experimental probes. We present the results and discussion in Sec.~\ref {results}, and conclude the paper in Sec.~\ref{concl}.
	
	\section{Model \& method}
	\label{model}
\begin{figure}[h]
		\centering
		\includegraphics[width=\linewidth]{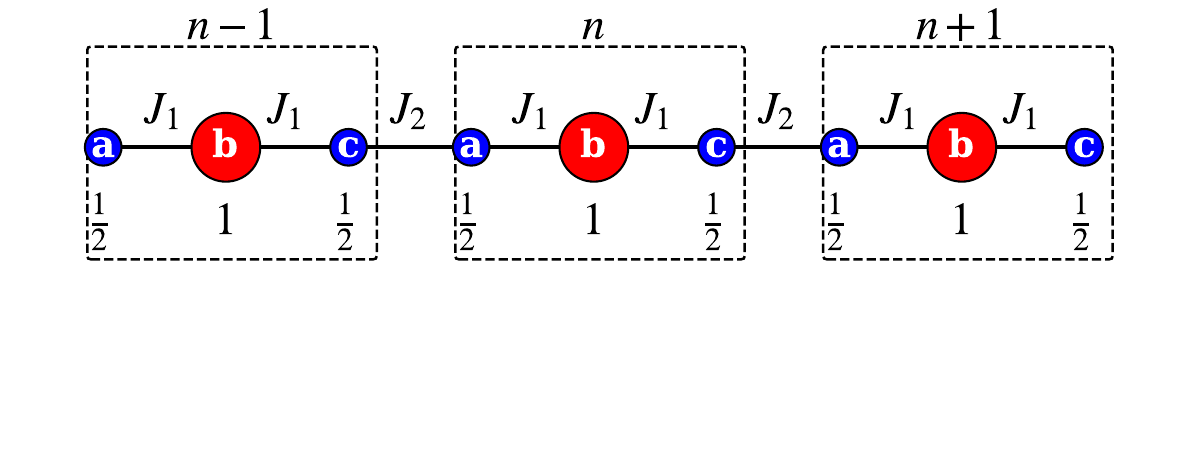}
		\caption{Schematic representation of the mixed spin trimer.  The blue sites represent the spin-1/2 moment, while the red sites denote the spin-1 moment.  A unit cell consists of two spin-1/2 ($a\&c$ sites) and one spin-1 moment ($b$ sites) as shown within the dashed box. $ J_1 $ represent the intra-trimer exchange interactions, whereas $J_2$ denotes the inter-trimer exchange interaction.}
		\label{fig1:slattice}
	\end{figure}

	We consider a one-dimensional chain of coupled mixed-spin trimers, with each unit cell comprising two spin-$1/2$ moments and one spin-1 moment arranged in a $(1/2,1,1/2)$ configuration. A schematic representation of the chain is shown in Fig.~\ref{fig1:slattice}, where $a$, $b$, and $c$ denote the spin-$1/2$, spin-1, and spin-$1/2$ sites, respectively, within each unit cell. The Hamiltonian describing this system is given by,
	\begin{equation}
		H = \sum_{n=1}^{L/3}[ J_1 \mathbf{S}_{n,a}\cdot\mathbf{S}_{n,b}+J_1  \mathbf{S}_{n,b}\cdot\mathbf{S}_{n,c}+J_2\mathbf{S}_{n,c}\cdot\mathbf{S}_{n+1,a}].
		\label{eq:Hamiltonian}
	\end{equation}
	where $\mathbf{S}_{n,a}$ , $\mathbf{S}_{n,c}$ are spin-$1/2$ operators on $a$ and $c$ sites, while $\mathbf{S}_{n,b}$ is a spin-1 operator on $b$ sites and $L$ is total number of sites. The summation over $n$ runs over the unit cells. The first and second terms describe intratrimer exchange interactions with coupling strength $J_1$, while the third term couples neighboring trimers via the exchange interaction $J_2$. We take both couplings to be antiferromagnetic ($J_1, J_2>0$) and impose periodic boundary conditions.  
	
	Within the ultrashort core-hole lifetime (UCL) approximation~\cite{PhysRevB.77.134428,van_den_Brink_2007,UKumar2019,pra_rixs}, both direct and indirect RIXS intensities can be expressed in terms of dynamical correlation functions. Direct RIXS probes single-spin excitations with $\Delta S=1$, described by the conventional dynamical spin structure factor associated with the spin operators $S_i^x$, $S_i^y$, and $S_i^z$. In contrast, indirect RIXS probes spin-conserving excitations with $\Delta S=0$, arising from the modulation of the nearest-neighbor exchange interaction. Its spectral response is governed by the dynamical correlation function of the bond operator $\mathbf{S}_i\cdot\mathbf{S}_{i+1}$~\cite{PhysRevB.83.245133,Schlappa2018}. The corresponding direct and indirect RIXS intensities are defined as,
	
	\begin{equation}
		\begin{aligned}
			I_l(q,\omega)&= \sum_m | \langle \psi_m|\frac{1}{\sqrt{L}}\sum_i e^{\iota qr_i}O^{l}_{i}|\psi_0\rangle |^2\\
			&\times \delta\left[\omega-(E_m-E_0)\right].
		\end{aligned}
		\label{eq:intensity}
	\end{equation}
	
	Here, $l$ labels the order of the dynamical response: $l=1$ denotes the single-spin or direct RIXS response, while $l=2$ denotes the two-spin or indirect RIXS response. The associated operators are $O_i^1=S_i^z$ and $O_i^2=\mathbf{S}_i\cdot\mathbf{S}_{i+1}$, respectively. Since $H$ is SU(2) symmetric, the single-spin response is isotropic. Therefore, we considered only the longitudinal spin operator $O_i^1=S_i^z$ to describe the direct RIXS response, as the transverse components yield identical dynamical structure factors. $|\psi_0\rangle$ and $|\psi_m\rangle$ denote the many-body ground state and $m$-th excited state, respectively, with energies $E_0$ and $E_m$. $q$ and $\omega$ are the momentum and energy transfers, respectively. The delta function in Eq.~\eqref{eq:intensity} is replaced by a Lorentzian function in the numerical calculations.
	
	\section{Results \& Discussion}
	\label{results}
	
	We have employed the Lanczos diagonalization~\cite{Lanczos1950,lanczos} to compute the dynamical response functions for L=24. We fix $J_1=1.0$ as the energy scale, and all other energies are measured in units of $J_1$. We first examine the energy-level structure of an isolated local trimer and two uncoupled trimers and subsequently consider the effects induced by coupling between neighboring trimers. We next present the single- and two-spin spectral responses and interpret the characteristic spectral features using energy-level analysis.
	
	\subsection{Energy Level Analysis}
	\textit{Local trimer:} For an isolated trimer, the two spin-$1/2$ moments can first be combined to form a singlet and a triplet state. Coupling these states to the central spin-1 moment gives
	
	\begin{equation}
		\frac{1}{2}\otimes 1\otimes\frac{1}{2}
		=
		0\oplus1\oplus1\oplus2.
		\label{eq:trimer_decomposition}
	\end{equation}
	Thus, the twelve-dimensional Hilbert space of an isolated mixed-spin trimer contains one singlet multiplet with total spin $S_{\mathrm{tot}}=0$, two triplet multiplets with $S_\mathrm{tot}=1$, and one quintet multiplet with $S_\mathrm{tot}=2$.
	
	The Hamiltonian of an isolated trimer will be $H_t=J_1\left(\mathbf{S}_{1,a}\cdot\mathbf{S}_{1,b}+\mathbf{S}_{1,b}\cdot\mathbf{S}_{1,c}\right)=J_1[\left(\mathbf{S}_{1,a}+\mathbf{S}_{1,c}\right)\cdot\mathbf{S}_{1,b}].$ We use  the combined edge spin $\mathbf{S}_{ac}=\mathbf{S}_{1,a}+\mathbf{S}_{1,c}$ and the total spin $\mathbf{S}_{\mathrm{tot}}=\mathbf{S}_{ac}+\mathbf{S}_{1,b}$. The two edge spins can combine to form $S_{ac}=0$ or $S_{ac}=1$. Consequently, the allowed total spins are $S_{\mathrm{tot}}=0,1,2$. Using the identity $\mathbf{S}_{ac}\cdot \mathbf{S}_{1,b}=\frac{1}{2}(\mathbf{S}_{\mathrm{tot}}^2-\mathbf{S}_{ac}^2-\mathbf{S}_{1,b}^2),$ the Hamiltonian of isolated trimer becomes $H_t=\frac{J_1}{2}(\mathbf{S}_{\mathrm{tot}}^2
	-\mathbf{S}_{ac}^2-\mathbf{S}_{1,b}^2).$ The corresponding energy eigenvalues are given by $E(S_{ac},S_{\mathrm{tot}})=\frac{J_1}{2}\left[S_{\mathrm{tot}}(S_{\mathrm{tot}}+1)-S_{ac}(S_{ac}+1)-S_{1,b}(S_{1,b}+1)\right].$ Substituting $S_{1,b}=1$, we obtain the following energy levels: $E(S_{ac}=0,S_{\mathrm{tot}}=1)=0$, $E(S_{ac}=1,S_{\mathrm{tot}}=0)=-2J_1$, $E(S_{ac}=1,S_{\mathrm{tot}}=1)=-J_1$, and $E(S_{ac}=1,S_{\mathrm{tot}}=2)=J_1$. The degeneracies of these levels are $3$, $1$, $3$, and $5$, respectively.
	\begin{table}[h]
		\centering
		\caption{Classification of the multiplets of an isolated mixed spin trimer. Here, $S_{\mathrm{tot}}$ denotes the total spin and $S_z$ its $z$-component, and $E$ represents the corresponding eigenenergy.}
		\label{tab:single_trimer}
		\begin{tabular}{c  c c c}
			\hline\hline
			Multiplet & $S_{\mathrm{tot}}$ & $S_z$ & $E$ \\
			\hline
			$|S\rangle$   & $0$ & $0$ & $-2J_1$ \\
			$|T_1\rangle$ & $1$ & $-1,0,+1$ & $-J_1$ \\
			$|T_2\rangle$ & $1$ & $-1,0,+1$ & $0$ \\
			$|Q\rangle$   & $2$ & $-2,-1,0,+1,+2$ & $J_1$ \\
			\hline\hline
		\end{tabular}
	\end{table}

	Hence, states can be classified into four categories: a singlet $|S\rangle$, two triplet multiplets $|T_1\rangle$ and $|T_2\rangle$, and a quintet $|Q\rangle$ with eigenenergies $-2J_1$, $-J_1$, $0$, and $J_1$, shown in Table~\ref{tab:single_trimer}. 
	It is worth noting that the two triplet states, $|T_1\rangle$ and $|T_2\rangle$, differ in the spin configuration of the two outer spin-$1/2$ sites. In $|T_1\rangle$, the outer spins form a singlet, whereas in $|T_2\rangle$, they form a triplet. Thus, although both states have total trimer spin $S_{\mathrm{tot}}=1$, they possess distinct internal spin structures. The presence of two inequivalent $S_{\mathrm{tot}}=1$ multiplets provides multiple channels for magnetic excitations.
	We refer to the excitation corresponding to the first triplet as the \emph{triplon-1} modes, the second triplet as the \emph{triplon-2} modes, and the quintet as the \emph{penton} modes. This decomposition of the local trimer Hilbert space into different total-spin multiplets allows us to identify the origin of the spectral features in dynamical structure factors.
	
	\begin{table}[h]
		\centering
		\caption{Classification of the two-trimer configurations obtained by combining the multiplets of two identical trimers. Total spin of the two-trimer configurations and their selection by rank-1 ($S^{z}_{i}$) and rank-0 ($\mathbf{S}_{i}\cdot\mathbf{S}_{i+1}$) operator, where the initial state is the singlet $|SS\rangle$. A check mark indicates that the configuration contains the required total-spin sector. $\Delta E$ is the excitation energy measured from the ground state.}
		\label{tab:two_trimer}
		\begin{tabular}{c c c c c c}
			\hline\hline
			Configuration & spin& $S_{\rm tot}$ & $S^{z}_{i}$ & $\mathbf{S}_{i}\cdot\mathbf{S}_{i+1}$ & $\Delta E$\\
			& coupling &  &  & \\
			\hline
			$ST_1$ & $0\otimes1$ & $1$ & $\checkmark$ & $\times$ & $J_1$ \\
			$ST_2$ & $0\otimes1$ & $1$ & $\checkmark$ & $\times$ & $2J_1$ \\
			$T_1T_1$ & $1\otimes1$ & $0\oplus1\oplus2$ & $\checkmark$ & $\checkmark$ & $2J_1$ \\
			$SQ$ & $0\otimes2$ & $2$ & $\times$ & $\times$ & $3J_1$\\
			$T_1T_2$ & $1\otimes1$ & $0\oplus1\oplus2$ & $\checkmark$ & $\checkmark$  & $3J_1$ \\
			$T_1Q$ & $1\otimes2$ & $1\oplus2\oplus3$ & $\checkmark$ & $\times$ & $4J_1$\\
			$T_2T_2$ & $1\otimes1$ & $0\oplus1\oplus2$ & $\checkmark$ & $\checkmark$ & $4J_1$\\
			$T_2Q$ & $1\otimes2$ & $1\oplus2\oplus3$ & $\checkmark$ & $\times$ & $5J_1$ \\
			$QQ$ & $2\otimes2$ & $0\oplus1\oplus2\oplus3\oplus4$ & $\checkmark$ & $\checkmark$  & $6J_1$ \\
			\hline\hline
		\end{tabular}
	\end{table}
	
	\textit{Two trimers:} For two identical uncoupled trimers, the corresponding states are formed from products of the individual trimer states. Since interchanging the two identical trimers does not change the energy, configurations related by $A B \leftrightarrow B A$ are equivalent, and we will not list them separately.
	\begin{figure}[h]
		\centering
		\includegraphics[width=\linewidth]{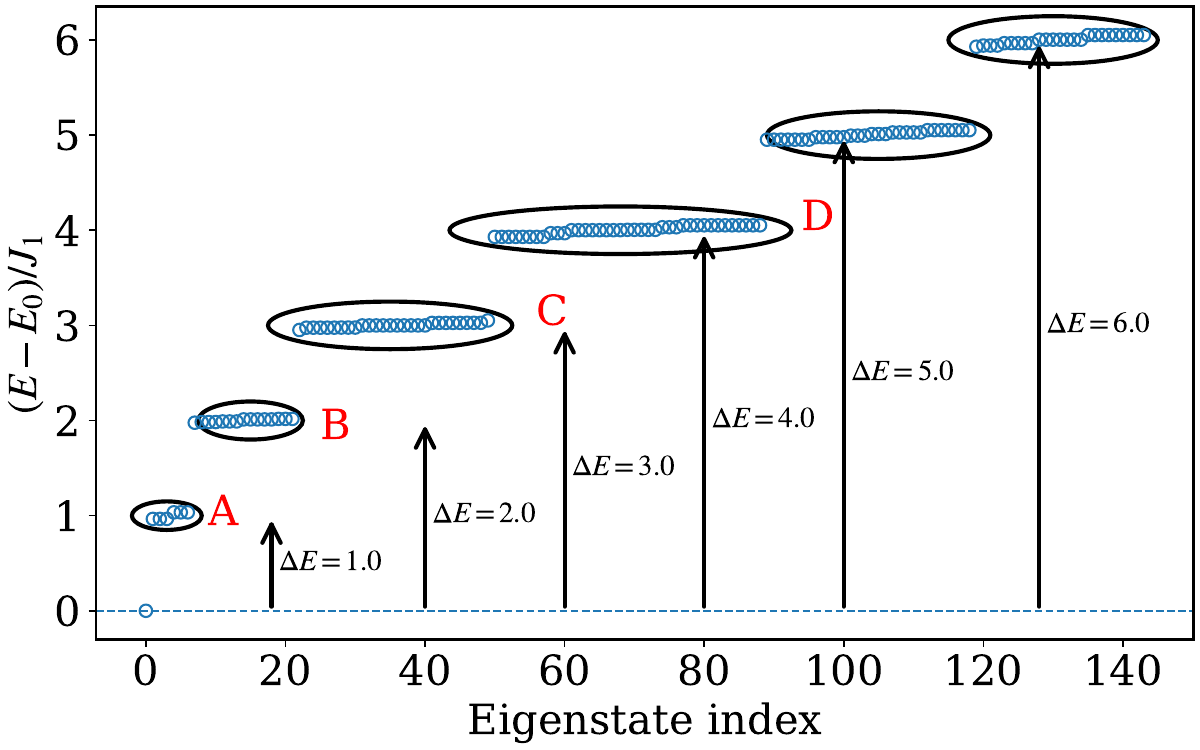}
		\caption{Energy levels of two coupled trimers with $J_2/J_1=0.1$. The ground state is a singlet with total spin $S=0$ and $S^{T}_z=0$. The excited states correspond to different spin configurations of the two-trimer system. Arrows indicate the possible transitions from the ground state to the excited states, with excitation energies centered around $\Delta E/J_1 \sim 1.0,\,2.0,\,3.0,\,4.0,\,5.0, $ and $6.0$. A, B, C, and D are the corresponding excitation modes discussed in the text.}
		\label{fig:twolevels}
	\end{figure}
	\begin{figure*}[!tbh]  
		\includegraphics[width=1.0\textwidth]{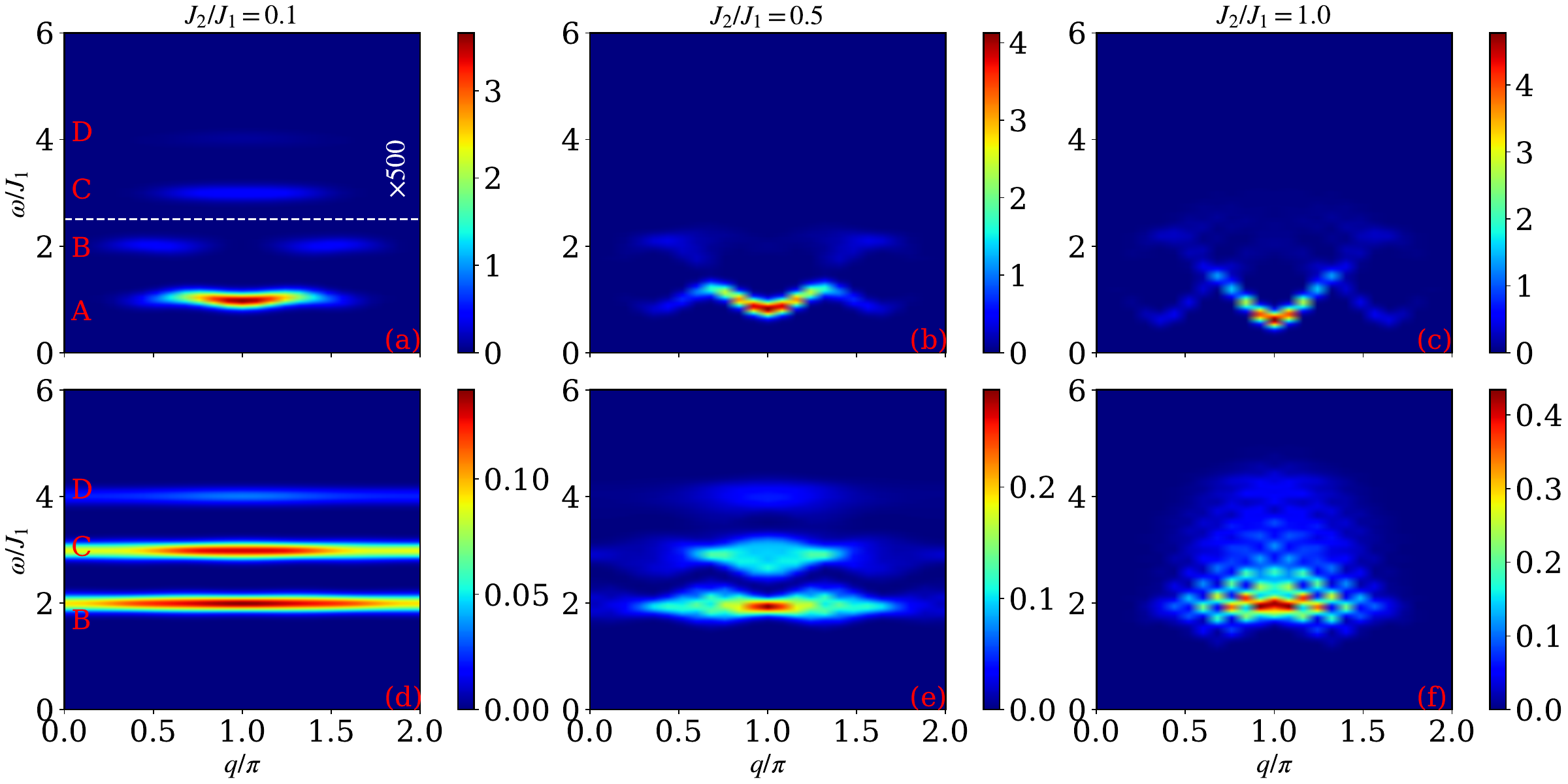}
		\caption{Momentum-resolved excitation spectrum of the mixed-spin $1/2$--$1$--$1/2$ trimer chain for $L=24$ sites and $J_1=1.0$. Panels (a)--(c) show the single-spin response for $J_2/J_1=0.1$, $0.5$, and $1.0$, respectively, while panels (d)--(f) show the corresponding two-spin response. For $J_2/J_1=0.1$, the intensity is multiplied by $500$ to highlight the high-energy fractalized modes. The single-spin response exhibits the \emph{triplon-1}, \emph{triplon-2}, composite modes of \emph{triplons} and composite modes of \emph{penton} $\&$ \emph{triplon}  at $\omega\sim J_1$, $2J_1$, $3J_1$ and $4J_1$, which are denoted by A, B, C, D respectively. The two-spin response reveals the \emph{triplon-2}, composite mode of \emph{triplon-1} $\&$ \emph{triplon-2} and composite mode of \emph{triplon-2} at $\omega/J_1\sim 2.0$, $3.0$, and $4.0$. As the ratio $J_2/J_1$ increases, the overlap between spectral features increases, resulting in mixing of distinct excitation modes.}
		\label{fig:dsf1}
	\end{figure*}
	In this picture, the two-trimer excitation energies are obtained by summing the energies of the constituent trimer states. Starting from the ground-state configuration $|SS\rangle$ at zero excitation energy, the first excited configuration is $|ST_1\rangle$ at $J_1$. The configurations $|ST_2\rangle$ and $|T_1T_1\rangle$ occur at $2J_1$, while $|SQ\rangle$ and $|T_1T_2\rangle $ occur at $3J_1$. Higher-energy sectors contain $|T_1Q\rangle$ and $|T_2T_2\rangle$ at $4J1$, $|T_2Q\rangle$ at $5J_1$, and $|QQ\rangle$ at $6J_1$ as shown in Table~\ref{tab:two_trimer}. These combinations provide a simple schematic description of the excitation hierarchy of the two-trimer system. Once the inter-trimer coupling $J_2$ is switched on, these discrete trimer levels are no longer strictly localized. The degeneracy associated with different trimers is lifted, and forms various excitation bands as shown in Fig.~\ref{fig:twolevels}.
	
	Table~\ref{tab:two_trimer} also illustrates the distinction between a microscopic configuration, its total spin, and allowed transitions for the two uncoupled trimers and their corresponding excitation energies.  The fourth and fifth columns of the table show the two trimer states accessible by the rank-one operator $ S_z$ and rank-zero operator $\mathbf{S}_{i}\cdot\mathbf{S}_{j}$, respectively. For a rank-one spin probe, only the $S_{\rm tot}=1$ component is accessible from the singlet ground state, while a rank-0 probe can access $S_{\rm tot}=0$. The check mark shows that the transition is allowed, while the cross indicates that the transition is forbidden by the spin selection rule. Some transitions are allowed by both rank-0 and rank-1 operators. For example, the $|T_1T_2\rangle$ configuration contains the total-spin sectors $S_{\rm tot}=0,1,2$. Thus, different total-spin components of the same microscopic configuration can be accessed by rank-1 and rank-0 operators.

	\subsection{Single-Spin Response}

	The single-spin dynamical structure factor $I_1(q,\omega)$ characterizes the magnetic excitations generated by the local spin operator acting on the ground state, thereby capturing the single-spin dynamical response of the system. We compute it using Eq.~\eqref{eq:intensity}. Panels (a), (b), and (c) of Fig.~\ref{fig:dsf1} depict the $I_{1}(q,\omega)$ over the full Brillouin zone. The spectra exhibit the excitation branches originating from the different local trimer multiplets. Panel (a) of Fig.~\ref{fig:dsf1} shows single spin-flip excitation spectra for $J_2/J_1=0.1$. Spectra are gapped with two pronounced features centered around $\omega/J_1\sim1.0$ and $\sim 2.0$. Most of the spectral weight is concentrated around $q=0$ in the lowest-energy branch. To understand this feature, we use the two-trimer analysis discussed above, which suggests it arises from a transition between the singlet ground state $|SS\rangle$ and the $|ST_1\rangle$ configuration. We refer to this excitation as the \emph{triplon-1} mode. The next pronounced feature appears at $\omega/J_1\sim2.0$. This feature can be attributed either to a transition from the singlet ground state to the $|ST_2\rangle$ configuration or to a transition from the singlet ground state to the $|T_1T_1\rangle$ configuration, and is termed a \emph{triplon-2}/two \emph{triplon-1} mode.
	
	The spectra also exhibit two weak-intensity features at $\omega/J_1\sim3.0$ and $\omega/J_1\sim4.0$, labeled as C and D, respectively. To make these high-energy features clearly visible, their spectral intensities have been multiplied by a factor of $500$. Within the two-trimer picture, the feature around $\omega/J_1\sim3.0$ can be understood as a composite excitation from the ground state $|SS\rangle$ to the $|T_1T_2\rangle$ sector. Since both $T_1$ and $T_2$ carry spin one, the $|T_1T_2\rangle$ sector contains total-spin $S_{\mathrm{tot}}=1$ component. The $S_{\mathrm{tot}}=1$ component is accessible from the singlet ground state through the rank-one single-spin operator, providing an explanation for the finite spectral weight observed near $\omega/J_1\sim3.0$. Similarly, the feature around $\omega/J_1\sim4.0$ can be understood from the transition between the $ | ST_1\rangle$ and $|T_1Q\rangle$, $|T_2T_2\rangle$ states. These transitions can also be directly identified in the energy-level diagram of the coupled two-trimer system shown in Fig.~\ref{fig:twolevels}. Thus, the energy-level structure of the coupled two-trimer system provides an intuitive interpretation of the different excitation energies observed in the dynamical response. In the strong-trimer limit ($J_2/J_1=0.1$), the excitation spectrum can also be understood using an effective Hamiltonian by treating the inter-trimer coupling perturbatively. The inter-trimer interaction allows local excitations to propagate along the chain and interact with each other.
	
	As we increase the inter-trimer coupling, the bandwidth of the two features increases, as shown in panel (b) for $J_2/J_1=0.5$. Upon further increasing the inter-trimer coupling ($J_2/J_1=1.0$), these features mix with the lower-energy mode. Consequently, the distinct spectral branches become difficult to resolve, giving rise to a pronounced broad dispersive feature. This evolution demonstrates how the inter-trimer interaction progressively transforms the fractionalized excitations into a broad dispersive feature.
	In the weak inter-trimer coupling regime, the mixed-spin trimer exhibits a finite gap in the single-spin-flip excitation spectrum. In contrast, previous studies of spin-1/2 trimers have reported gapless excitations~\cite{Cheng2022-sum-rule,pra_rixs}, highlighting the role of the internal spin structure in shaping the low-energy excitation spectrum. 
	
	\subsection{Two-Spin Response}
	
	We now turn to the dynamical response associated with two-spin excitation spectra measurable via indirect RIXS. The two-spin-flip response operator, $O^{2}_i$, can couple to states with weak or vanishing matrix elements in the single-spin channel, thereby revealing additional spectral features beyond the single-spin excitation branches. The coexistence of two different kinds of spin moments can lead to a richer structure of multiparticle excitations than in a uniform spin-$1/2$ chain.
	We calculate the $I_{2}(q,\omega)$ defined by Eq.~\eqref{eq:intensity}  using lanczos diagonalisation. It reveals features distinct from the direct RIXS response discussed above.  Panel (d) of Fig.~\ref{fig:dsf1} shows the two-spin-flip dynamical response for $J_2/J_1=0.1$, which exhibits three pronounced features around $\omega/J_1\sim 2.0$, $3.0$, $4.0$ and labeled as B, C, D respectively. It should be noted that the feature at $\omega/J_1\sim 1.0$ is absent in the spectra. Its absence follows from the spin-selection rule of the bond operator $O_i^2$, which, being a rank-zero operator, preserves the total spin.

	With a two-trimer description, the ground state $|SS\rangle$ is a singlet, $S_{\rm tot}=0$, whereas the $|ST_1\rangle$ configuration, consisting of a singlet and a triplet trimer, has $S_{\rm tot}=1$. Consequently, the transition $|SS\rangle\rightarrow|ST_1\rangle$ is forbidden in the two-spin response, which explains the absence of a feature at $\omega/J_1=1.0$. At $\omega/J_1\sim2.0$, however, the $|T_1T_1\rangle$ configuration becomes relevant. Since two spin-1 triplets can combine according to $1\otimes1=0\oplus1\oplus2$, they contain a total-spin singlet component. The transition from $|SS\rangle$ to this singlet component of $|T_1T_1\rangle$ is therefore allowed by the selection rule and can contribute to the finite spectral weight in two-spin flip response around  $\omega/J_1\sim2.0$. This feature is represented by B, spanning the whole Brillouin zone and termed composite \emph{triplon-1} modes. One of the main differences between the single-spin and two-spin flip response at $J_2/J_1=0.1$ is the presence of finite spectral weight at the zone boundary ($q=0 \& 2\pi$) in the latter. This difference arises because the uniform bond operator $O^{2}_i$ does not commute with $H$, which leads to the vanishing of the matrix element. The next feature emerges around $\omega/J_1\sim3.0$, which are the composite \emph{triplon-1} $\&$ \emph{triplon-2} modes and can be associated with the $|SS\rangle\rightarrow|T_1T_2\rangle$ transition. $I_{2}(q,\omega)$ exhibits additional spectral weight, with a pronounced feature emerging at an energy around $\omega/J_1\sim4.0$. This feature arises from the transition from the ground state to the $|T_2T_2\rangle$ excited state and is termed a composite \emph{triplon-2} mode. As $J_2$ increases, the inter-trimer coupling enhances the dispersion of the two-spin excitations, resulting in a progressive broadening of their spectral bandwidths. Consequently, the individual spectral features increasingly overlap and become less distinct. At $J_2/J_1=1.0$, the distinct excitation features coalesce, forming a broad continuum-like spectrum. 
	
	\section{Conclusions}
	\label{concl}
	We investigated the excitation spectrum of a quantum spin chain composed of an alternating mixed-spin motif $1/2-1-1/2$. We studied the momentum and frequency resolved dynamical response of the system using both single- and two-spin-flip operators. We find that the direct RIXS response reveals the \emph{triplon-1}, \emph{triplon-2}, composite \emph{triplons} excitations and composite \emph{triplon-2} $\&$ \emph{penton} modes at $\omega/J_1=1.0$, $2.0$, $3.0$, and $4.0$ respectively. On the other hand, indirect RIXS spectra reveal the \emph{triplon-2} modes, the composite mode of \emph{triplon-1}, \emph{triplon-2}, as well as composite excitations involving combinations of \emph{triplon-2} at $\omega/J_1=2.0$, $3.0$, and $4.0$, respectively. The mixed-spin trimer system exhibits gapped excitation spectra, reflecting the distinct low-energy excitation structure associated with the coexistence of spin-$1/2$ and spin-$1$ moments, in contrast to the corresponding uniform spin-$1/2$ trimer chains~\cite{Bera2022,Cheng2022-sum-rule,pra_rixs}.

	We systematically examined the evolution of the excitation spectrum as the relative strengths of inter-trimer interactions are varied. When the inter-trimer coupling is weak, the excitation spectrum retains strong signatures of fractionalization, whereas increasing $J_2$ enhances correlations between neighboring trimers and leads to substantial modifications of the excitation energies and spectral weights. The comparison between the single-spin and two-spin responses allows us to distinguish excitations associated primarily with local spin fluctuations from those arising from fluctuations of the exchange bonds. The excitation modes predicted here could be investigated experimentally using RIXS. Direct RIXS at the Cu and Ni $L$-edges can probe single-spin excitations over a broad energy range. Owing to its sensitivity to multiple spin-flip processes, indirect RIXS at the Cu and Ni $K$-edges may provide an experimental means to probe two-spin excitations.

	The momentum-resolved spectral weights associated with direct and indirect RIXS processes provide a means of probing quantum correlations beyond the excitation spectrum and offer access to operator-dependent quantum Fisher information~\cite{Hauke2016,qfi}. An interesting direction for future work is to investigate the Fisher information of trimer systems using their dynamical susceptibilities, thereby exploring a connection between their excitation spectra and quantum information measures.

	\section*{Acknowledgments}
	The author thanks Soumya Bera for fruitful discussions on related topics. The author acknowledges financial support from the Anusandhan National Research Foundation~(ANRF), India through NPDF.  The author also acknowledges support from IIT Bombay during the initial stage of this work. The author thanks the National Supercomputing Mission~(NSM) for providing computing resources of `PARAM Rudra' at IIT Bombay, implemented by C-DAC and supported by the Ministry of Electronics and Information Technology~(MeitY) and the Department of Science and Technology~(DST), India.

	\section*{Data Availability}
	The data supporting the findings of this study are not publicly available but can be obtained from the author upon reasonable request.

\end{document}